%% file: main.tex
\documentclass[aps,prd,onecolumn,10pt,nofootinbib]{revtex4-2}
\usepackage{mathrsfs}
\usepackage{amsmath}
\usepackage{amssymb}
\usepackage{graphicx}
\usepackage{multirow}
\usepackage{color}
\usepackage{slashed}
\usepackage[hidelinks]{hyperref}
\allowdisplaybreaks
\begin{document}
\title{\boldmath Four-body semileptonic $B$ decays and the extraction of $|V_{ub}|$ in the perturbative QCD approach}
\author{Chao-Qi Zhang$^1$}\email{E-mail: cqzhang@nnu.edu.cn}
\author{Jia-Ying Wang$^1$}\email{E-mail: wangjiaying200307@163.com}
\author{Ya Li$^1$}\email{E-mail: liyakelly@163.com(corresponding author)}
\author{Da-Cheng Yan$^2$}\email{E-mail: yandac@126.com(corresponding author)}
\author{Zhi-Peng Xing$^1$}\email{E-mail: zpxing@nnu.edu.cn(corresponding author)}
\author{Rui-Lin Zhu$^1$}\email{E-mail: rlzhu@njnu.edu.cn(corresponding author)} 
\affiliation{$^1$Department of Physics and Institute of Theoretical Physics, Nanjing Normal University, Nanjing 210023, Jiangsu, China}
\affiliation{$^2$School of Mathematics and Physics, Changzhou University, Changzhou 213164, Jiangsu, China}
\date{\today}
\begin{abstract}
We study the four-body semileptonic decays
$B\to P_1P_2\ell\nu_\ell$ and
$B\to P_1P_2\nu\bar\nu$ in the perturbative QCD approach,
with the meson pairs $\pi\pi$, $K\pi$, and $K\bar K$
in the regions dominated by the $P$-wave resonances
$\rho(770)$, $K^*(892)$, and $\phi(1020)$, respectively.
Using two-meson distribution amplitudes, we calculate
the charged-current $B\to\pi\pi$ and $B_s\to K\pi$
transition form factors, while the corresponding
flavor-changing neutral-current form factors are taken
from our companion study.
We parametrize the dependence on the meson-pair invariant
mass and $q^2$ by combining resonance line shapes with
a truncated $z$ expansion, retaining the finite resonance
widths and extrapolating the large-recoil results over
the physical $q^2$ range.
The resulting form factors are used to predict branching
fractions for three charged-current and six
neutral-current channels in specified kinematic intervals.
Our predictions for the partial branching fractions of
$B_u^+\to\pi^+\pi^-\ell^+\nu_\ell$ are compatible with
the Belle measurements within the quoted uncertainties.
Using the measured partial branching fraction in
$0.6<m_{\pi\pi}<0.9~\mathrm{GeV}$ and
$0<q^2<4~\mathrm{GeV}^2$, we extract
$|V_{ub}|=(3.87\pm0.15{}^{+0.47}_{-0.43})\times10^{-3}$.
We also obtain the $B_u^+\to\rho^0\ell^+\nu_\ell$
branching fraction through the narrow-width relation
and determine
$|V_{ub}|=(3.66\pm0.28\pm0.13)\times10^{-3}$
using the corresponding experimental average.
The first and second uncertainties are theoretical
and experimental, respectively. 
The two determinations are compatible within the
quoted uncertainties. Future measurements of partial
branching fractions in specified meson-pair mass and
$q^2$ intervals will test these predictions and help
improve the determination of $|V_{ub}|$.
\end{abstract}
\maketitle
\raggedbottom
\input{sections/section1}
\input{sections/section2}
\input{sections/section3}
\input{sections/section4}
\input{sections/section5}
\clearpage
\begin{acknowledgments}
We thank Shan Cheng, Zhou Rui, and Hsiang-nan Li for helpful discussions. This work is supported by National Natural Science Foundation of China under Grant Nos. 12675119, 12675120, 12322503, 12375088, 12335003, and 12405113. Chao-Qi Zhang is supported by Postgraduate Research \& Practice Innovation Program of Jiangsu Province No. KYCX25\_1937.
\end{acknowledgments}
\bibliographystyle{unsrt}
\bibliography{ref}
\end{document}

%% file: sections/section1.tex
\section{Introduction}\label{sec:sec1}
Semileptonic $B$ decays provide important information
on quark flavor mixing and hadronic transition dynamics.
The charged-current transition $b\to u\ell^-\bar\nu_\ell$
allows the extraction of the Cabibbo--Kobayashi--Maskawa
(CKM) matrix element $|V_{ub}|$
\cite{Cabibbo:1963yz,Kobayashi:1973fv}.
The persistent difference between its inclusive and
exclusive determinations motivates further studies
of exclusive decay channels
\cite{HFLAV:2022esi,ParticleDataGroup:2024cfk}.
The flavor-changing neutral-current (FCNC) transitions
$b\to(d,s)\nu\bar\nu$ occur through loop diagrams in
the standard model (SM) and are sensitive to possible
new-physics contributions
\cite{Buchalla:1995vs,Brod:2010hi}.
Compared with the charged-dilepton modes, the dineutrino
modes are free from virtual-photon contributions and
the associated long-distance effects.
For both charged-current and neutral-current exclusive
decays, reliable hadronic form factors are essential
for quantitative predictions and comparisons with data.

The decays $B\to V\ell\nu_\ell$ and
$B\to V\nu\bar\nu$, with $V=\rho$, $K^*$, or $\phi$,
are reconstructed through the strong decays
$V\to P_1P_2$.
The physical final states therefore contain two
pseudoscalar mesons, and their distributions depend
on both the meson-pair invariant mass and the
momentum transfer squared $q^2$.
A four-body description makes this dependence explicit
and allows branching fractions to be calculated
in the kinematic intervals used in experimental analyses.
It also incorporates the finite width of the
intermediate resonance, which is particularly relevant
for the broad $\rho$ meson.
Contributions from other partial waves and nonresonant
amplitudes can be considered within the same physical
final state
\cite{Faller:2013dwa,Kang:2013jaa,Meissner:2013pba}.

The Belle measurement of $B_u^+\to\pi^+\pi^-\ell^+\nu_\ell$ provides partial
branching fractions in bins of the dipion invariant
mass and $q^2$~\cite{Belle:2020xgu}.
These data allow direct comparisons with four-body
calculations and the extraction of $|V_{ub}|$
in specified kinematic regions.
Belle II has also measured the branching fraction
and $q^2$ spectrum of
$B_u^+\to\rho^0\ell^+\nu_\ell$~\cite{Belle-II:2024xwh},
providing experimental input for the extraction
of $|V_{ub}|$ from the vector-meson channel.
Experimental searches have set upper limits on
the branching fractions of the neutral-current
decays $B\to V\nu\bar\nu$
\cite{Belle:2013tnz,Belle:2017oht}.
These measurements and limits motivate the study
of charged-current and neutral-current four-body
decays within a common two-meson framework.

The hadronic form factors required for these decays
have been studied using several theoretical methods.
Light-cone sum rules (LCSRs) have been used to calculate
$B\to\pi\pi$ and $B\to K\pi$ form factors
at large recoil
\cite{Cheng:2017smj,Descotes-Genon:2019bud,Cheng:2025hxe}.
Dispersive and partial-wave analyses describe
meson-meson rescattering and separate contributions
with different angular momenta
\cite{Faller:2013dwa,Kang:2013jaa}.
In the two-meson DA formalism, the distribution amplitudes
describe the longitudinal momentum distribution of partons
in an energetic meson pair, while timelike form factors
encode the resonance structure and strong phases
\cite{Muller:1994ses,Diehl:1998dk,Polyakov:1998ze,Diehl:2000uv}.
The Gegenbauer moments of these DAs have been constrained
using data on multibody $B$ decays
\cite{Wang:2016rlo,Rui:2018hls,Yan:2025ocu}.
Using the same DA parameters to predict semileptonic
decay rates allows their applicability across different
decay processes to be tested against experimental data.

We employ the perturbative QCD (PQCD) approach based
on $k_\mathrm{T}$ factorization to calculate the charged-current
$B\to\pi\pi$ and $B_s\to K\pi$ transition form factors
\cite{Keum:2000wi,Keum:2000ph,Lu:2000em,Kurimoto:2001zj}.
It has also been applied to the semileptonic 
baryon decay~\cite{Rui:2025iwa,Zou:2026awm}.
In this approach, parton transverse momenta are retained
in the hard kernels, and the nonperturbative dynamics
is incorporated into the hadronic distribution amplitudes.
The definition of transverse-momentum-dependent wave
functions and the treatment of rapidity singularities
have been investigated through non-dipolar Wilson links
and rapidity resummation
\cite{Li:2014xda,Li:2012md}.
Sudakov and threshold resummations suppress contributions
from large transverse separations and endpoint regions
\cite{Li:1999kna,Li:2001ay}.
Using the $B$-meson and two-meson DAs, we evaluate
the transition form factors at large recoil.
We then combine the resonance line shapes with
a truncated $z$ expansion to describe their dependence
on the meson-pair invariant mass and $q^2$,
and to extrapolate the results to higher $q^2$.
The resulting form factors are used to calculate
branching fractions in specified kinematic intervals,
retaining the finite widths of the intermediate resonances.

We consider three charged-current channels and six
FCNC channels with neutrinos in the final state.
The FCNC $B\to P_1P_2$ form factors are taken from
our companion study of $B\to P_1P_2\ell^+\ell^-$
\cite{Zhang:2026FourBody}.
Using these form factors together with the
charged-current results calculated here, we predict
branching fractions in specified meson-pair mass
and $q^2$ intervals.
We focus on the regions dominated by the
$P$-wave resonances $\rho(770)$, $K^*(892)$,
and $\phi(1020)$, retaining their finite widths
in the four-body calculation.
We also obtain the corresponding three-body
branching fractions through the narrow-width relation.
The Belle partial branching fraction for
$B_u^+\to\pi^+\pi^-\ell^+\nu_\ell$ and the experimental
average for $B_u^+\to\rho^0\ell^+\nu_\ell$
are then used to extract $|V_{ub}|$.
The two extractions allow us to compare the results
obtained from a measured four-body rate at large recoil
and from the three-body branching fraction integrated
over the full physical $q^2$ range.

The remainder of this paper is organized as follows.
Section~\ref{sec:sec2} presents the theoretical framework,
including the kinematics, two-meson DAs, transition
form factors, and differential decay rates.
Section~\ref{sec:sec3} gives the numerical inputs,
the calculated form factors, and their parametrization.
In Sec.~\ref{sec:sec4}, we discuss the branching fractions,
compare our predictions with available measurements
and other theoretical results, and extract $|V_{ub}|$.
Section~\ref{sec:sec5} summarizes our main results.

%% file: sections/section2.tex
\section{Theoretical framework}\label{sec:sec2}
\subsection{Kinematics and \texorpdfstring{$k_\mathrm{T}$}{kT} factorization}\label{sec:kT}
In the $B$ meson rest frame, the momenta of the initial meson, the meson pair $p=p_1+p_2$, and the lepton pair $q=q_1+q_2$ are parametrized as
\begin{align}
    p_B=\frac{m_B}{\sqrt{2}}(1,1,\mathbf{0}_\mathrm{T}),\quad
    p=\frac{m_B}{\sqrt{2}}(f^-,f^+,\mathbf{0}_\mathrm{T}),\quad 
    q=\frac{m_B}{\sqrt{2}}(g^+,g^-,\mathbf{0}_\mathrm{T}),
\end{align}
where $m_B$ is the $B$ meson mass. The kinematic factors $f^{\pm}$ and $g^{\pm}$ are given by
\begin{align}
    f^{\pm}&=\frac{1}{2}\left[1+\eta_1-\eta_2\pm\sqrt{(1-\eta_1+\eta_2)^2-4\eta_2}\right],\notag\\
    g^{\pm}&=\frac{1}{2}\left[1-\eta_1+\eta_2\pm\sqrt{(1-\eta_1+\eta_2)^2-4\eta_2}\right],
\end{align}
with $\eta_i=\omega_i^2/m_B^2$ and $\omega_1^2=p^2$ and $\omega_2^2=q^2$ being the invariant mass squared of the meson and lepton pairs. The transverse momenta of the valence quarks are retained in the PQCD approach based on the $k_{\mathrm{T}}$ factorization. We thus choose the spectator momenta $k_1$ in the $B$ meson and $k_2$ in the meson pair as
\begin{align}
    k_1=\left(x_1p_B^+,0,\mathbf{k}_{1\mathrm{T}}\right),\quad 
    k_2=\left(0,x_2p^-,\mathbf{k}_{2\mathrm{T}}\right),
\end{align}
here $x_i$ and $\mathbf{k}_{i\mathrm{T}}$ denote the longitudinal momentum fractions and transverse momenta of the spectator partons, respectively. In evaluating the hard kernels at large recoil, we neglect the small components $k_2^+$ and $k_1^-$, while retaining the parton transverse momenta. For the meson and lepton pairs, we introduce the longitudinal and transverse polarization vectors
\begin{align}
    \epsilon_p^L=\frac{1}{\sqrt{2\eta_1}}(-f^-,f^+,\mathbf{0}_\mathrm{T}),\quad
    \epsilon_q^L=\frac{1}{\sqrt{2\eta_2}}(g^+,-g^-,\mathbf{0}_\mathrm{T}),\quad
    \epsilon_p^T=\epsilon_{q}^T=(0,0,\mathbf{1}_\mathrm{T}),
\end{align}
which satisfy the normalization conditions $\epsilon_{p}^2=\epsilon_{q}^2=-1$ and the orthogonality requirements $\epsilon_{p}\cdot p=\epsilon_{q}\cdot q=0$.

The individual final-state momenta are parametrized following the kinematic conventions of the four-body analysis~\cite{Rui:2021kbn}:
\begin{align}
    p_1&=\left(\frac{m_B}{\sqrt{2}}\left(1-\zeta_1+\frac{r_{11}-r_{12}}{2\eta_1}\right)f^-,
    \frac{m_B}{\sqrt{2}}\left(\zeta_1+\frac{r_{11}-r_{12}}{2\eta_1}\right)f^+,
    \mathbf{p}_\mathrm{T}\right),\notag\\
    p_2&=\left(\frac{m_B}{\sqrt{2}}\left(\zeta_1-\frac{r_{11}-r_{12}}{2\eta_1}\right)f^-,
    \frac{m_B}{\sqrt{2}}\left(1-\zeta_1-\frac{r_{11}-r_{12}}{2\eta_1}\right)f^+,
    -\mathbf{p}_\mathrm{T}\right),\notag\\
    q_1&=\left(\frac{m_B}{\sqrt{2}}\left(\zeta_2+\frac{r_{21}-r_{22}}{2\eta_2}\right)g^+,
    \frac{m_B}{\sqrt{2}}\left(1-\zeta_2+\frac{r_{21}-r_{22}}{2\eta_2}\right)g^-,
    \mathbf{q}_\mathrm{T}\right),\notag\\
    q_2&=\left(\frac{m_B}{\sqrt{2}}\left(1-\zeta_2-\frac{r_{21}-r_{22}}{2\eta_2}\right)g^+,
    \frac{m_B}{\sqrt{2}}\left(\zeta_2-\frac{r_{21}-r_{22}}{2\eta_2}\right)g^-,
    -\mathbf{q}_\mathrm{T}\right),
\end{align}
here $r_{ij}=m_{ij}^2/m_B^2$, where $m_{1j}$ and $m_{2j}$ denote the masses of the particles in the meson and lepton pairs, respectively. The variables $\zeta_i$ are related to the longitudinal momentum fractions by
\begin{align}\label{eq:fspmf}
    \frac{p_{1}^-}{p^-}=\zeta_1+\frac{r_{11}-r_{12}}{2\eta_1},\quad
    \frac{q_{1}^+}{q^+}=\zeta_2+\frac{r_{21}-r_{22}}{2\eta_2}.
\end{align}
The magnitudes of the transverse momenta $\mathbf{p}_\mathrm{T}$ and $\mathbf{q}_\mathrm{T}$ are constrained by the on-shell mass relations to be
\begin{align}
    |\mathbf{p}_\mathrm{T}|^2=\omega_1^2[\zeta_1(1-\zeta_1)+\alpha_1],\quad
    |\mathbf{q}_\mathrm{T}|^2=\omega_2^2[\zeta_2(1-\zeta_2)+\alpha_2],
\end{align}
with the mass-dependent factors $\alpha_i$ given by
\begin{align}
    \alpha_i=\frac{(r_{i1}-r_{i2})^2}{4\eta_i^2}-\frac{r_{i1}+r_{i2}}{2\eta_i}.
\end{align}
The conditions $|\mathbf p_{\mathrm T}|^2\geq0$ and $|\mathbf q_{\mathrm T}|^2\geq0$ give $(1-\sqrt{1+4\alpha_i})/2\leq\zeta_i\leq(1+\sqrt{1+4\alpha_i})/2$. 

\begin{figure}[htbp]
    \centering
    \includegraphics[width=0.5\linewidth]{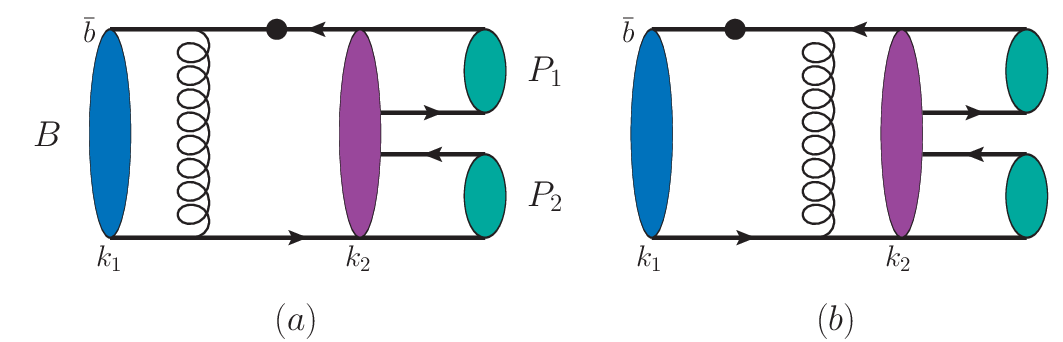}
    \caption{Leading-order hard-scattering diagrams for the $B\to P_1P_2$ transition form factors. The filled circle denotes the weak-current insertion.}
    \label{fig:feynman}
\end{figure}

The hadronic transition matrix element has the following factorization structure in the PQCD approach. Here $\mathcal A$ denotes the hadronic quantity, rather than the complete semileptonic decay amplitude:
\begin{align}
    \mathcal{A}=\Phi_B\otimes H\otimes\Phi_{P_1P_2}\otimes e^{-S}\otimes S_t,
\end{align}
the hard kernel $H$ is calculated from the diagrams in Fig.~\ref{fig:feynman}, while $\Phi_B$ and $\Phi_{P_1P_2}$ describe the nonperturbative dynamics of the initial meson and the final meson pair. The symbol $\otimes$ denotes convolution over parton momentum fractions and transverse variables. The factors $e^{-S}$ and $S_t$ arise from $k_{\mathrm{T}}$ and threshold resummations and suppress contributions from large transverse separations and endpoint regions. The operator definitions of transverse-momentum-dependent wave functions and the treatment of rapidity logarithms have been studied in~\cite{Li:2014xda,Li:2012md}. The explicit hard kernels used for the transition form factors are given in our companion study \cite{Zhang:2026FourBody}.

\subsection{Light-cone distribution amplitudes}
We retain the following Lorentz structure for the $B$ meson wave function in impact-parameter space~\cite{Kurimoto:2001zj,Lu:2002ny,Li:2003yj,Xiao:2011tx,Li:2012md}:
\begin{align}\label{B-DA}
    \Phi_B(x,b)=\frac{i}{\sqrt{2N_c}}(\slashed{p}_B+m_B)\gamma_5\phi_B(x,b),
\end{align}
here $b$ is the impact parameter conjugate to the parton transverse momentum and $N_c$ is the number of colors.  For the present calculation, we adopt a model with Gaussian dependence on $b$:
\begin{align}
    \phi_B(x,b)=N_Bx^2(1-x)^2
    \mathrm{exp}\left[-\frac{m_B^2x^2}{2\omega_{B}^2}-\frac{\omega_{B}^2b^2}{2}\right].
\end{align}
The normalization constant $N_B$ is fixed by the decay constant $f_B$:
\begin{align}
    \int_0^1\phi_B(x,b=0)dx=\frac{f_B}{2\sqrt{2N_c}}.
\end{align}
We use $\omega_B=0.40~\mathrm{GeV}$ for $B_u^+$ and $B_d^0$ and $\omega_{B_s}=0.48~\mathrm{GeV}$ for $B_s^0$~\cite{Hua:2020usv}, varying each parameter by $10\%$ in the numerical analysis. For the $B$ meson wave function, we retain the Lorentz structure in Eq.~\eqref{B-DA}~\cite{Kurimoto:2001zj,Chen:2002pz} and additional structures are not included in the present calculation.

For the $P$-wave meson pair, we retain the longitudinal and transverse DAs through twist-3~\cite{Wang:2016rlo,Rui:2018hls,Yan:2025ocu}. In the following expressions, $\omega=\omega_1$, $\zeta=\zeta_1$, and $\alpha=\alpha_1$:
\begin{align}
    \Phi_P^{L}(x,\zeta,\omega)=&\frac{1}{\sqrt{2N_c}}
    \left[\omega\slashed{\epsilon}_L\phi_P^0(x,\omega)+\omega\phi_P^s(x,\omega)
    +\frac{\slashed{p}_1\slashed{p}_2-\slashed{p}_2\slashed{p}_1}{\omega(2\zeta-1)}
    \phi_P^t(x,\omega)\right](2\zeta-1),\notag\\
    \Phi_P^{T}(x,\zeta,\omega)=&\frac{1}{\sqrt{2N_c}}
    \left[\gamma_5\slashed{\epsilon}_{T}\slashed{p}\phi_P^T(x,\omega)
    +\omega\gamma_5\slashed{\epsilon}_{T}\phi_P^a(x,\omega)
    +i\omega\frac{\epsilon^{\mu\nu\rho\sigma}\gamma_{\mu}
    \epsilon_{T\nu}p_{\rho}n_{-\sigma}}{p\cdot n_-}
    \phi_P^v(x,\omega)\right]\sqrt{\zeta(1-\zeta)+\alpha}.
\end{align}
The lightlike vector $n_-$ is directed along the minus light-cone direction. The functions $\phi_P^0$ and $\phi_P^T$ are twist-2 DAs, while $\phi_P^{s,t,a,v}$ are twist-3 DAs. Their Gegenbauer expansions are
\begin{align}
    \phi_{\pi\pi}^0(x,\omega^2)&=\frac{3F_{\pi\pi}^{\|}(\omega^2)}{\sqrt{2N_c}}
    x(1-x)\left[1+a^0_{2\rho}\frac{3}{2}(5t^2-1)\right],\notag\\
    \phi_{\pi\pi}^s(x,\omega^2)&=\frac{3F_{\pi\pi}^{\perp}(\omega^2)}{2\sqrt{2N_c}}
    t\left[1+a^s_{2\rho}(10x^2-10x+1)\right],\notag\\
    \phi_{\pi\pi}^t(x,\omega^2)&=\frac{3F_{\pi\pi}^{\perp}(\omega^2)}{2\sqrt{2N_c}}
    t^2\left[1+a^t_{2\rho}\frac{3}{2}(5t^2-1)\right],\notag\\ 
    \phi_{\pi\pi}^T(x,\omega^2)&=\frac{3F_{\pi\pi}^{\perp}(\omega^2)}{\sqrt{2N_c}}
    x(1-x)\left[1+a^{T}_{2\rho}\frac{3}{2}(5t^2-1)\right],\notag\\
    \phi_{\pi\pi}^a(x,\omega^2)&=\frac{3F_{\pi\pi}^{\|}(\omega^2)}{4\sqrt{2N_c}}
    t\left[1+a_{2\rho}^a(10x^2-10x+1)\right],\notag\\
    \phi_{\pi\pi}^v(x,\omega^2)&=\frac{3F_{\pi\pi}^{\|}(\omega^2)}{8\sqrt{2N_c}}
    \left[1+t^2+a^v_{2\rho}(3t^2-1)\right],\notag\\
    \phi_{K\pi}^0(x,\omega^2)&=\frac{3F_{K\pi}^{\|}(\omega^2)}{\sqrt{2N_c}}
    x(1-x)\left[1+a_{1K^*}^{||}3t+a_{2K^*}^{||}\frac{3}{2}(5t^2-1)\right],\notag\\
    \phi_{K\pi}^s(x,\omega^2)&=\frac{3F_{K\pi}^{\perp}(\omega^2)}{2\sqrt{2N_c}}t,\notag\\
    \phi_{K\pi}^t(x,\omega^2)&=\frac{3F_{K\pi}^{\perp}(\omega^2)}{2\sqrt{2N_c}}t^2,\notag\\
    \phi_{K\pi}^T(x,\omega^2)&=\frac{3F_{K\pi}^{\perp}(\omega^2)}{\sqrt{2N_c}}
    x(1-x)\left[1+a_{1K^*}^{\perp}3t+a_{2K^*}^{\perp}\frac{3}{2}(5 t^2-1)\right],\notag\\
    \phi_{K\pi}^a(x,\omega^2)&=\frac{3F_{K\pi}^{\|}(\omega^2)}{4\sqrt{2N_c}}t,\notag\\
    \phi_{K\pi}^v(x,\omega^2)&=\frac{3F_{K\pi}^{\|}(\omega^2)}{8\sqrt{2N_c}}(1+t^2),\notag\\
    \phi_{K\bar{K}}^0(x,\omega^2)&=\frac{3F_{K\bar{K}}^{\|}(\omega^2)}{\sqrt{2N_c}}
    x(1-x)\left[1+a^0_{2\phi}\frac{3}{2}(5t^2-1)\right],\notag\\ 
    \phi_{K\bar{K}}^s(x,\omega^2)&=\frac{3F_{K\bar{K}}^{\perp}(\omega^2)}{2\sqrt{2N_c}}t,\notag\\  
    \phi_{K\bar{K}}^t(x,\omega^2)&=\frac{3F_{K\bar{K}}^{\perp}(\omega^2)}{2\sqrt{2N_c}}t^2,\notag\\ 
    \phi_{K\bar{K}}^T(x,\omega^2)&=\frac{3F_{K\bar{K}}^{\perp}(\omega^2)}{\sqrt{2N_c}}
    x(1-x)\left[1+a^{T}_{2\phi}\frac{3}{2}(5t^2-1)\right],\notag\\
    \phi_{K\bar{K}}^a(x,\omega^2)&=\frac{3F_{K\bar{K}}^{\|}(\omega^2)}{4\sqrt{2N_c}}t,\notag\\
    \phi_{K\bar{K}}^v(x,\omega^2)&=\frac{3F_{K\bar{K}}^{\|}(\omega^2)}{8\sqrt{2N_c}}(1+t^2),
\end{align}
here $t=1-2x$. We adopt the following Gegenbauer moments, normalization constants, and associated parameter ranges from the phenomenological analyses~\cite{Rui:2018hls,Yan:2025ocu}:
\begin{align}
    a^0_{2\rho}&=0.16\pm0.10,\quad a^s_{2\rho}=-0.11\pm0.14,\quad a^t_{2\rho}=-0.21\pm0.04,\notag\\ 
    a_{2\rho}^{T}&=0.50\pm0.50,\quad a_{2\rho}^{a}=0.40\pm0.40,\quad a_{2\rho}^{v}=-0.50\pm 0.50,\notag\\
    a_{1K^*}^{||}&=0.45\pm0.11,\quad a_{2K^*}^{||}=-0.75\pm0.08,\quad a_{1K^*}^\perp=0.61\pm0.21,\notag\\ 
    a_{2K^*}^{\perp}&=0.45\pm0.06,\quad a^0_{2\phi}=-0.54\pm0.14,\quad a^T_{2\phi}=0.77\pm0.04,\notag\\
    N_{\pi\pi}&=1.05\pm0.04,\quad N_{K\pi}=1.48\pm0.03,\quad N_{K\bar{K}}=1.22\pm0.03.
\end{align}

For the $K^*(892)$ and $\phi(1020)$ contributions to the $K\pi$ and $K\bar K$ channels, we use a relativistic Breit--Wigner (RBW) line shape~\cite{Li:2019pzx,Li:2019hnt}:
\begin{align}\label{eq:bwshape}
    F^{\|}_{PP}(\omega^2)=N_{PP}\frac{m_R^2}{m^2_R-\omega^2-im_R\Gamma_R(\omega^2)},
\end{align}
with $m_R$ and $\Gamma_R$ being the pole mass and width. The mass-dependent width is written as
\begin{align}
    \Gamma_R(\omega^2)=\Gamma_R\frac{m_R}{\omega}\frac{k(\omega)^3}{k(m_R)^3},
\end{align}
the quantity $k(\omega)$ is the magnitude of either daughter meson momentum in the meson-pair rest frame, and $k(m_R)$ is its value at the resonance mass:
\begin{align}
    k(\omega)=\frac{\sqrt{\lambda(\omega^2,m_1^2,m_2^2)}}{2\omega},
\end{align}
with the K$\ddot{a}$ll$\acute{e}$n function $\lambda(a,b,c)=a^2+b^2+c^2-2(ab+ac+bc)$. For the $\pi\pi$ channel, we use the Gounaris--Sakurai (GS) line shape to describe the $\rho(770)$ contribution~\cite{BaBar:2012bdw,Yan:2023yvx}. The general timelike form factor can also include $\rho$--$\omega$ interference and excited $\rho$ states~\cite{BaBar:2012bdw,Li:2016tpn}:
\begin{eqnarray}\label{GS}
    F^\parallel_{\pi\pi}(\omega^2)=N_{\pi\pi}\left[{\rm GS}_\rho(\omega^2,m_{\rho},\Gamma_{\rho})
    \frac{1+c_{\omega}{\rm BW}_{\omega}(\omega^2,m_{\omega},\Gamma_{\omega})}{1+c_{\omega}}
    +\Sigma c_j{\rm GS}_j(\omega^2,m_j,\Gamma_j)\right]\left(1+\Sigma c_j\right)^{-1},
\end{eqnarray}
here $m_{\rho,\omega,j}$ and $\Gamma_{\rho,\omega,j}$ are the resonance masses and widths, and $c_\omega$ and $c_j$ are their relative weights. The index $j$ runs over $\rho(1450)$, $\rho(1700)$, and $\rho(2254)$. In the present calculation, only the $\rho(770)$ contribution is retained, corresponding to $c_\omega=c_j=0$ in Eq.~\eqref{GS}. The GS function is
\begin{align}\label{eq:gsshape}
    {\rm GS}_\rho(\omega^2,m_{\rho},\Gamma_{\rho})
    =\frac{m_\rho^2\left[1+d(m_\rho)\Gamma_\rho/m_\rho\right]}
    {m_\rho^2-\omega^2+f(\omega^2,m_\rho,\Gamma_\rho)-im_\rho\Gamma(\omega^2,m_\rho,\Gamma_\rho)},
\end{align}
with the kinematic factors
\begin{align}
    \Gamma(s,m_\rho,\Gamma_\rho)&=\Gamma_\rho\frac{s}{m_\rho^2}
    \left[\frac{\beta_\pi(s)}{\beta_\pi(m_\rho^2)}\right]^3,\notag\\
    d(m)&=\frac{3}{\pi}\frac{m_\pi^2}{g^2(m^2)}\ln\left[\frac{m+2g(m^2)}{2m_\pi}\right]
    +\frac{m}{2\pi g(m^2)}-\frac{m_\pi^2m}{\pi g^3(m^2)},\notag\\
    f(s,m,\Gamma)&=\frac{\Gamma m^2}{g^3(m^2)}\left[g^2(s)\left(h(s)-h(m^2)\right)
    +(m^2-s)g^2(m^2)h'(m^2)\right],\notag\\
    g(s)&=\frac{1}{2}\sqrt{s}\beta_\pi(s),\notag\\
    h(s)&=\frac{2}{\pi}\frac{g(s)}{\sqrt{s}}\ln\left[\frac{\sqrt{s}+2g(s)}{2m_\pi}\right],\notag\\
    \beta_\pi(s)&=\sqrt{1-4m_\pi^2/s}.
\end{align}
For the transverse timelike form factor, we adopt $F_{PP}^{\perp}(\omega^2)/F_{PP}^{\parallel}(\omega^2)\simeq f_V^T/f_V$~\cite{Wang:2016rlo}, where $f_V$ and $f_V^T$ are the vector and tensor decay constants of the intermediate resonance.
\subsection{Definition of \texorpdfstring{$B\to P_1P_2$}{B to P1 P2} form factors}
We define the transition form factors through the matrix elements of the vector, axial-vector, tensor, and pseudotensor currents, using the conventions of~\cite{Cheng:2017smj,Descotes-Genon:2019bud}:
\begin{align}\label{eq:ffs}
    i\langle P_1(p_1)P_2(p_2)|\bar{q}\gamma^\mu b|B(p_B)\rangle
    &=F_\perp v^\mu_\perp,\notag\\
    -i\langle P_1(p_1)P_2(p_2)|\bar{q}\gamma^\mu\gamma_5b|B(p_B)\rangle
    &=F_tv^\mu_t+F_0v^\mu_0+F_\|v^\mu_\|,\notag\\
    \langle P_1(p_1)P_2(p_2)|\bar{q}\sigma^{\mu\nu}q_\nu b|B(p_B)\rangle
    &=F_\perp^Tv^\mu_\perp,\notag\\
    \langle P_1(p_1)P_2(p_2)|\bar{q}\sigma^{\mu\nu}q_\nu\gamma_5b|B(p_B)\rangle
    &=F_0^Tv^\mu_0+F_\|^Tv^\mu_\|.
\end{align}
To define the kinematic basis, we introduce $\Delta m^2=p_1^2-p_2^2=m_{11}^2-m_{12}^2$ and the auxiliary momentum
\begin{align}
    \bar{p}^\mu=\left(1-\frac{\Delta m^2}{p^2}\right)p_1^\mu-\left(1+\frac{\Delta m^2}{p^2}\right)p_2^\mu.
\end{align}
We also define $\lambda_B=\lambda(m_B^2,p^2,q^2)$, with $\lambda(a,b,c)=a^2+b^2+c^2-2(ab+ac+bc)$. The basis vectors are
\begin{align}\label{eq:pt0pp}
    v^\mu_t&=\frac{q^\mu}{\sqrt{q^2}},\quad
    v^\mu_\|=\frac{1}{\sqrt{p^2}}\left[\bar{p}^\mu
    -\frac{4(q\cdot p)(q\cdot\bar{p})}{\lambda_B}p^\mu
    +\frac{4p^2(q\cdot\bar{p})}{\lambda_B}q^\mu\right],\notag\\
    v^\mu_0&=\frac{2\sqrt{q^2}}{\sqrt{\lambda_B}}
    \left[p^\mu-\frac{q\cdot p}{q^2}q^\mu\right],\quad
    v^\mu_\perp=\frac{2}{\sqrt{p^2}\sqrt{\lambda_B}}
    i\epsilon^{\mu\nu\rho\sigma}q_\nu p_{\rho}\bar{p}_{\sigma}.
\end{align}
The generalized form factors depend on $p^2$, $q^2$, and $q\cdot\bar p$. The last variable describes the relative angular dependence of the two-meson state. In this work, we retain the $P$-wave contribution described by the two-meson DAs above. Only the vector and axial-vector form factors enter the SM decay rates considered here; the tensor form factors provide inputs for studies of tensor interactions.
\subsection{Effective Hamiltonian for four-body semileptonic B decays}
The SM effective Hamiltonian for the charged-current transition $b\to u\ell^-\bar\nu_\ell$ is~\cite{Buchalla:1995vs,Rui:2025bsu}
\begin{align}
    \mathcal{H}_\mathrm{eff}=\frac{G_F}{\sqrt{2}}V_{ub}
    [\bar{u}\gamma^\mu(1-\gamma_5)b][\bar{\ell}\gamma_\mu(1-\gamma_5)\nu_\ell].
\end{align}
The charge-conjugate modes are described by the Hermitian-conjugate Hamiltonian. For $b\to q\nu\bar\nu$, with $q=d,s$, the effective Hamiltonian for one neutrino flavor is~\cite{Buchalla:1995vs,Rui:2025ajk}
\begin{align}
    \mathcal{H}_{\mathrm{eff}}=-\frac{G_F}{\sqrt{2}}\frac{\alpha_{\mathrm{em}}}{2\pi}V_{tb}V_{tq}^*
    C^{LL}_{\mathrm{SM}}[\bar{q}\gamma^{\mu}(1-\gamma_5)b][\bar{\nu}\gamma_{\mu}(1-\gamma_5)\nu],
\end{align}
here $\alpha_{\mathrm{em}}$ is the electromagnetic coupling. We use the SM Wilson coefficient~\cite{Zhang:2024rmb}
\begin{align}
    C^{LL}_{\mathrm{SM}}=-X_t/\sin^2(\theta_W)=-6.32(7),
\end{align}
with $X_t=1.462(17)$. The short-distance calculation includes NLO QCD corrections~\cite{Buchalla:1992zm,Buchalla:1998ba,Misiak:1999yg} and two-loop electroweak contributions~\cite{Brod:2010hi}.
\subsection{Differential decay rates of four-body semileptonic B decays}
We denote the final-state lepton pair by $\ell_1\ell_2$, representing either $\ell^-\bar\nu_\ell$ or $\nu\bar\nu$, with the charge-conjugate modes understood. The five-fold differential decay width for $B\to P_1P_2\ell_1\ell_2$ is
\begin{eqnarray}\label{eq:decayrate1}
    \frac{d^5\Gamma}{ds_1ds_2d\zeta_1d\zeta_2d\phi}=\frac{\sqrt{\lambda_B\lambda_H\lambda_L}}
    {2^{13}\pi^6m_B^3s_1s_2\sqrt{1+4\alpha_1}\sqrt{1+4\alpha_2}}|\mathcal{A}|^2,
\end{eqnarray}
here $s_1=\omega_1^2=p^2$, $s_2=q^2$, $\lambda_H=\lambda(s_1,m_{11}^2,m_{12}^2)$, and $\lambda_L=\lambda(s_2,m_{21}^2,m_{22}^2)$. The angle $\phi$ denotes the relative azimuthal angle between the meson and lepton decay planes, with $0\leq\phi<2\pi$.

The invariant amplitude of $b\to u\ell\bar{\nu}$ can be written as
\begin{align}
    i\mathcal{A}=-\frac{G_F}{\sqrt{2}}V_{ub}F^\mu L_\mu,
\end{align}
with the hadronic matrix elements parameterized by the form factors
\begin{align}
    F^\mu=i\langle P_1(p_1)P_2(p_2)|\bar{u}\gamma^\mu(1-\gamma_5)b|B(p_B)\rangle
    =F_\perp v_\perp^\mu+F_\|v_\|^\mu+F_0v_0^\mu+F_tv_t^\mu,
\end{align}
and the leptonic matrix element taking the standard $V-A$ form
\begin{align}
    L_\mu=\bar{u}_\ell(q_1)\gamma_\mu(1-\gamma_5)v_\nu(q_2).
\end{align}
Integrating over $\zeta_1$, $\zeta_2$, and $\phi$ in their physical ranges gives
\begin{align}
    \frac{d^2\Gamma}{ds_1ds_2}=\frac{G_F^2|V_{ub}|^2\sqrt{\lambda_B\lambda_H\lambda_L}\beta_\ell}
    {9\cdot2^{10}\pi^5m_B^3s_1}\Bigg\{\frac{3-\beta_\ell}{2}
    \left[|F_0|^2+\frac{2\lambda_H}{s_1^2}\left(|F_\parallel|^2+|F_\perp|^2\right)\right]
    +\frac{3}{2}(1-\beta_\ell)|F_t|^2\Bigg\}.
\end{align}
Here $\beta_\ell=1-m_\ell^2/q^2$. We neglect the electron and muon masses in the numerical calculation and set $\beta_\ell=1$. The term proportional to $|F_t|^2$ therefore does not contribute in this limit.

The invariant amplitude of $b\to(d,s)\nu\bar{\nu}$ can be written as
\begin{align}
    i\mathcal{A}=\frac{G_F}{\sqrt{2}}\frac{\alpha_\mathrm{em}}{2\pi}V_{tb}V^*_{tq}C^{LL}_{\mathrm{SM}}F^\mu L_\mu,
\end{align}
with the hadronic matrix elements parameterized by the form factors
\begin{align}
    F^\mu=i\langle P_1(p_1)P_2(p_2)|\bar{q}\gamma^\mu(1-\gamma_5)b|B(p_B)\rangle
    =F_\perp v_\perp^\mu+F_\|v_\|^\mu+F_0v_0^\mu+F_tv_t^\mu,
\end{align}
and the corresponding leptonic matrix element for the neutrino pair
\begin{align}
    L_\mu=\bar{u}_\nu(q_1)\gamma_\mu(1-\gamma_5)v_\nu(q_2).
\end{align}
Integrating over $\zeta_1$, $\zeta_2$, and $\phi$ in their physical ranges gives
\begin{align}
    \frac{d^2\Gamma}{ds_1ds_2}=|G_F\alpha_\mathrm{em}V_{tb}V^*_{tq}C^{LL}_{\mathrm{SM}}|^2
    \frac{\sqrt{\lambda_B\lambda_H\lambda_L}}{9\cdot 2^{12}\pi^7m_B^3s_1}
    \left(\frac{2\lambda_{H}}{s_1^2}|F_\||^2+\frac{2\lambda_{H}}{s_1^2}|F_\perp|^2+|F_0|^2\right).
\end{align}
The above rate is given for one neutrino flavor. The total dineutrino rate is obtained by summing over the three neutrino flavors, giving a factor of 3 for the flavor-universal SM coefficient used here.

The partial branching fraction in a region $\Omega$ is obtained from
\begin{align}
    \Delta\mathcal B_\Omega=\tau_B\int_\Omega ds_1\,ds_2\,\frac{d^2\Gamma}{ds_1\,ds_2}.
\end{align}
The physical region satisfies $(m_{11}+m_{12})^2\leq s_1\leq(m_B-m_{21}-m_{22})^2$ and $(m_{21}+m_{22})^2\leq s_2\leq(m_B-\sqrt{s_1})^2$. The mass windows and $q^2$ bins used for the predictions are specified in the numerical analysis.

%% file: sections/section3.tex
\section{Numerical analysis}\label{sec:sec3}
\subsection{Input parameters}
In the numerical calculations, we use the following input parameters. The meson masses $m$ and widths $\Gamma$ in units of GeV are taken from PDG~\cite{ParticleDataGroup:2024cfk}
\begin{align}
    m_{B_u^+}&=5.279,\quad m_{B_d^0}=5.280,\quad m_{B_s^0}=5.367,\notag\\ 
    m_\rho&=0.775,\quad m_{K^*}=0.896,\quad m_\phi=1.019,\notag\\
    m_{K^\pm}&=0.494,\quad m_{K^0}=0.498,\quad m_{\pi^\pm}=0.140,\quad m_{\pi^0}=0.135,\notag\\
    \Gamma_\rho&=0.147,\quad \Gamma_{K^*}=0.0473,\quad \Gamma_\phi=0.00425.
\end{align}
The lifetimes in units of $\mathrm{ps}$ are also taken from PDG~\cite{ParticleDataGroup:2024cfk}
\begin{align}
    \tau_{B_u^+}=1.638,\quad \tau_{B_d^0}=1.517,\quad \tau_{B_s^0}=1.516.
\end{align}
For the decay constants $f$ in units of GeV, we adopt~\cite{Yan:2025ocu}
\begin{align}
    f_{B_u^+}&=0.21,\quad f_{B_d^0}=0.21,\quad f_{B_s^0}=0.24,\notag\\
    f_\rho&=0.216,\quad f_{K^*}=0.217,\quad f_\phi=0.215,\notag\\
    f^T_\rho&=0.184,\quad f^T_{K^*}=0.185,\quad f_\phi^T=0.186.
\end{align}
The CKM inputs follow the Wolfenstein parametrization~\cite{ParticleDataGroup:2024cfk}
\begin{align}
    \lambda=0.22501\pm0.00068,\quad A=0.826^{+0.016}_{-0.015},\quad
    \bar{\rho}=0.1591\pm0.0094,\quad \bar{\eta}=0.3523^{+0.0073}_{-0.0071}.
\end{align}

The theoretical uncertainties arise from three sources. The first is obtained by the shape parameters $\omega_{B_{(s)}}$. The second originates from the uncertainties in the Gegenbauer moments of the two-meson DAs. The third is estimated by varying the hard scale $t$ within the range $0.75t$ to $1.25t$, thereby accounting for the effects of higher-order QCD corrections. These three uncertainties are added in quadrature to yield the total theoretical error in our results.
\subsection{Result of \texorpdfstring{$B\to P_1P_2$}{B to P1 P2} form factors}
The longitudinal form factor contains an overall factor of $\sqrt{q^2}$, which causes it to either vanish or diverge in the $q^2\to0$ limit. To circumvent this issue, our subsequent discussion in this subsection will factor out this term and employ the redefined form factors as follows
\begin{align}
    F'_0=\sqrt{q^2}F_0,\quad F'_t=\sqrt{q^2}F_t,\quad F^{T\prime}_0=F^{T}_0/\sqrt{q^2}.
\end{align}
The numerical results of the form factors presented in this work are listed in table~\ref{tab:pqcdffs}. In the limit of momentum transfer $q^2=0$, the form factors of the decay amplitude must satisfy strict kinematic constraints. It can be clearly observed that all given decay modes strictly satisfy the relation between the longitudinal and time-like form factors, $F'_0=F'_t$. Similarly, an exact correspondence is also exhibited between the tensor form factors, $F_\perp^T=F_\parallel^T$. These strictly equal values not only fulfill the requirements of the kinematic limit but also verify the numerical self-consistency of this computational framework in the $q^2\to0$ region. Furthermore, the transverse and longitudinal form factors, $F_\perp$ and $F_\parallel$, are numerically very close but exhibit a finite difference. For instance, in the $B_u^+\to\pi^+\pi^-$ channel, $F_\perp$ is $27$, whereas $F_\parallel$ is $23$. This minor splitting reflects the finite-mass effects on heavy quark effective theory (HQET) in the large recoil kinematic region.

\begin{table}[htbp]
    \caption{Values of form factors at $\omega_1=m_R$ and $q^2=0$. The $F_\perp$, $F_\parallel$, and $F_0^{T\prime}$ are dimensionless, whereas $F_0'$, $F_t'$, $F_\perp^T$, and $F_\parallel^T$ are given in units of GeV. Theoretical uncertainties from $\omega_{B_{(s)}}$, the Gegenbauer moments of the two-meson DAs, and the variation of the hard scale $t$ are added in quadrature.}
    \label{tab:pqcdffs}
    \centering
    \renewcommand{\arraystretch}{1.2}
    \begin{tabular}{lccccccc}
    \hline\hline
    Modes & $F_\perp$ & $F_\parallel$ & $F'_0$ & $F'_t$ & $F_\perp^T$ & $F_\parallel^T$ & $F_0^{T\prime}$ \\
    \hline
    $B_u^+ \to \pi^+ \pi^-$     & $27^{+8}_{-6}$      & $23^{+7}_{-7}$      & $236^{+45}_{-34}$    & $236^{+45}_{-34}$    & $134^{+39}_{-34}$    & $134^{+39}_{-34}$    & $30^{+7}_{-4}$ \\
    $B_d^0 \to \pi^- \pi^0$     & $39^{+11}_{-10}$    & $32^{+11}_{-9}$     & $334^{+66}_{-47}$    & $334^{+66}_{-47}$    & $190^{+55}_{-48}$    & $190^{+55}_{-48}$    & $43^{+9}_{-7}$ \\
    $B_s^0 \to \bar{K}^0 \pi^-$ & $63^{+16}_{-10}$    & $65^{+15}_{-11}$    & $326^{+82}_{-59}$    & $326^{+82}_{-59}$    & $338^{+76}_{-59}$    & $338^{+76}_{-59}$    & $60^{+15}_{-10}$ \\
    \hline\hline
    \end{tabular}
\end{table}

Comparing the form factor values in table~\ref{tab:pqcdffs} with the theoretical predictions based on LCSR in the literature reveals the consistencies and discrepancies between different calculation methods. For the $\bar{B}_d^0\to\pi^+\pi^0$ decay mode, the LCSR prediction in Ref.~\cite{Cheng:2017smj} is $F'_t=348\pm41$. This is in good agreement with the corresponding numerical value $F'_t=334_{-47}^{+66}$ for the $B_d^0\to\pi^-\pi^0$ channel in this work. However, for the transverse components of this mode, Ref.~\cite{Cheng:2017smj} yields $F_\perp=74\pm20$ and $F_\parallel=76\pm20$. These are significantly higher than the $F_\perp=39_{-10}^{+11}$ and $F_\parallel=32_{-9}^{+11}$ given in this work. The significant discrepancy between these two methods requires further detailed investigation.
\subsection{Extrapolation of form factors}
In the framework of the PQCD approach, the transition form factors are strictly calculable only in the large recoil region (low $q^2$), where the hard gluon exchange mechanism dominates. To reliably evaluate the observables over the entire physical phase space, one must extrapolate the form factors to the high-$q^2$ region. This requires a robust double-variable parameterization that simultaneously accounts for the momentum transfer squared $q^2$ and the invariant mass $\omega_1$ of the meson pair.

For the $q^2$-dependence, we adopt the BCL parametrization~\cite{Bourrely:2008za}
\begin{align}
    z(q^2)=\frac{\sqrt{t_+-q^2}-\sqrt{t_+-t_0}}{\sqrt{t_+-q^2}+\sqrt{t_+-t_0}},
\end{align}
with
\begin{align}
    t_{\pm}=(m_B\pm\omega_1)^2,\quad t_0=t_+\left(1-\sqrt{1-t_-/t_+}\right),
\end{align}
then the form factor can be expressed as
\begin{align}
    F^{\mathrm{fit}}(q^2)=\frac{F(0)}{1-q^2/m_\text{pole}^2}
    \times\left\{1+\sum_{j=1}^{N}a_{j}\big[z(q^2)^j-z(0)^j\big]\right\},
\end{align}
where $F(0)$ represents the form factor value at the maximum recoil point ($q^2=0$). We find that the $N=1$ fit already yields excellent results, and including the $N=2$ term does not lead to a significant improvement in the fit quality. We therefore adopt the reduced one-parameter form with $N=1$, retaining only $a$ to describe the $q^2$-dependence. For the $\omega_1$-dependence, we considered the parameterization scheme that employs the timelike form factor within the two-meson DAs. The corresponding expressions are given in Eqs.~(\ref{eq:bwshape}) and (\ref{eq:gsshape}). Then the combined two-variable form factor is constructed as
\begin{align}
    F^{\mathrm{fit}}_i(\omega_1,q^2)=\frac{F_i(m_R,0)\left\{1+a_{i}\big[z(q^2)-z(0)\big]\right\}}{1-q^2/m_{i,\text{pole}}^2}
    \times c_i\left|\frac{m_R^2}{m^2_R-\omega_1^2-im_R\Gamma_R(\omega_1^2)}\right|,
\end{align}
for the $K\pi$ and $K\bar{K}$ channels, and
\begin{align}
    F^{\mathrm{fit}}_i(\omega_1,q^2)=&\frac{F_i(m_\rho,0)\left\{1+a_{i}\big[z(q^2)-z(0)\big]\right\}}{1-q^2/m_{i,\text{pole}}^2}
    \times c_i\left|\frac{m_\rho^2\left[1+d(m_\rho)\Gamma_\rho/m_\rho\right]}
    {m_\rho^2-\omega_1^2+f(\omega_1^2,m_\rho,\Gamma_\rho)-im_\rho\Gamma(\omega_1^2,m_\rho,\Gamma_\rho)}\right|,
\end{align}
for the $\pi\pi$ channel. $F_i(m_R,0)$ denotes the value of the form factor evaluated at zero momentum transfer, where the invariant mass of the meson pair equals the central mass of the resonance. The parameter $m_\text{pole}$ represents the pole mass, its specific values can be found in Ref.~\cite{Gao:2019lta}. 

\begin{figure}
    \centering
    \includegraphics[width=0.9\linewidth]{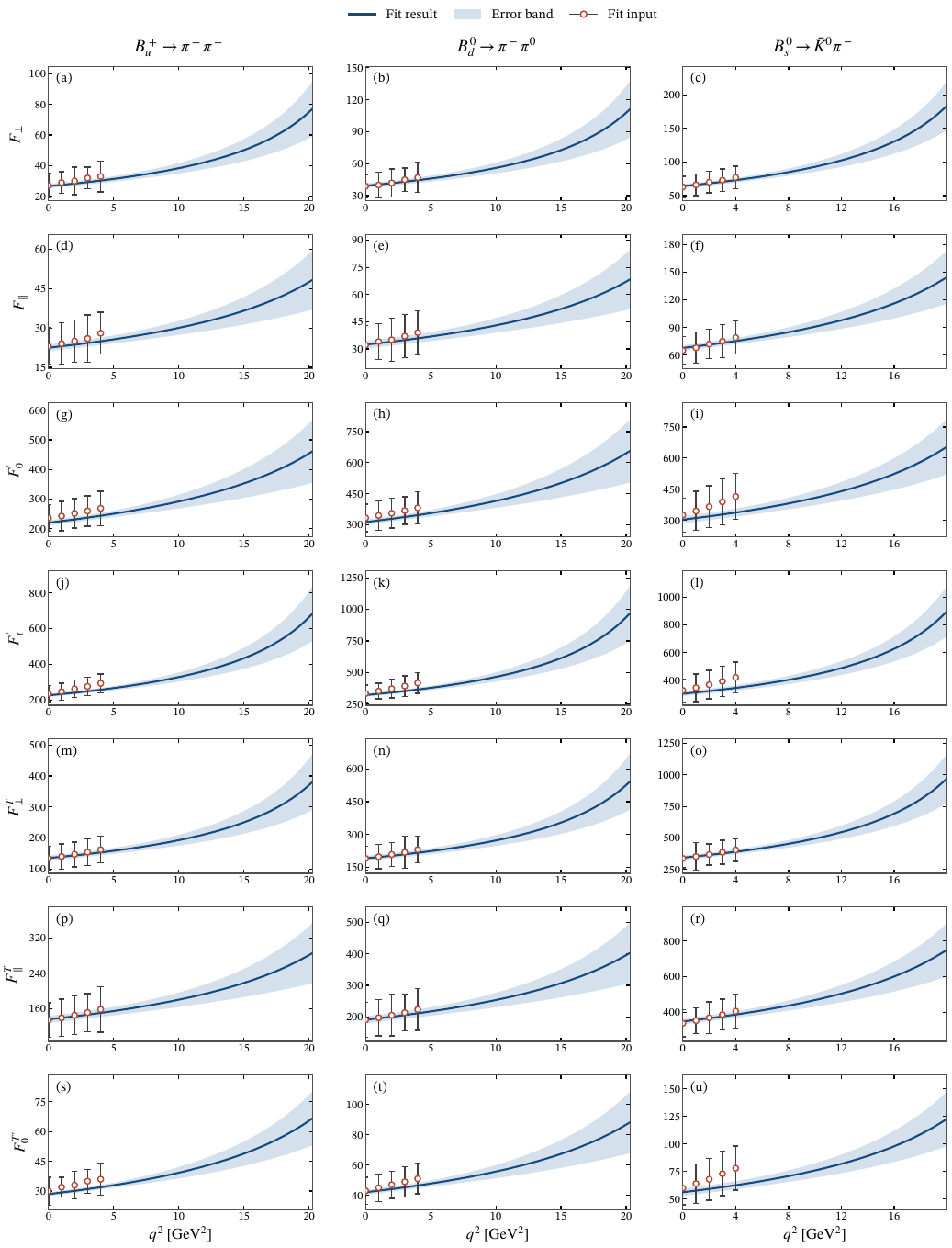}
    \caption{Form-factor curves as functions of $q^2$ at $\omega_1=m_R$. The curves are the independent fits, the points denote the PQCD inputs, and the shaded regions indicate the corresponding fit bands. The $q^2$ ranges from $0$ to $(m_B-m_R)^2$.}
    \label{fig:fitq2}
\end{figure}

\begin{figure}
    \centering
    \includegraphics[width=0.9\linewidth]{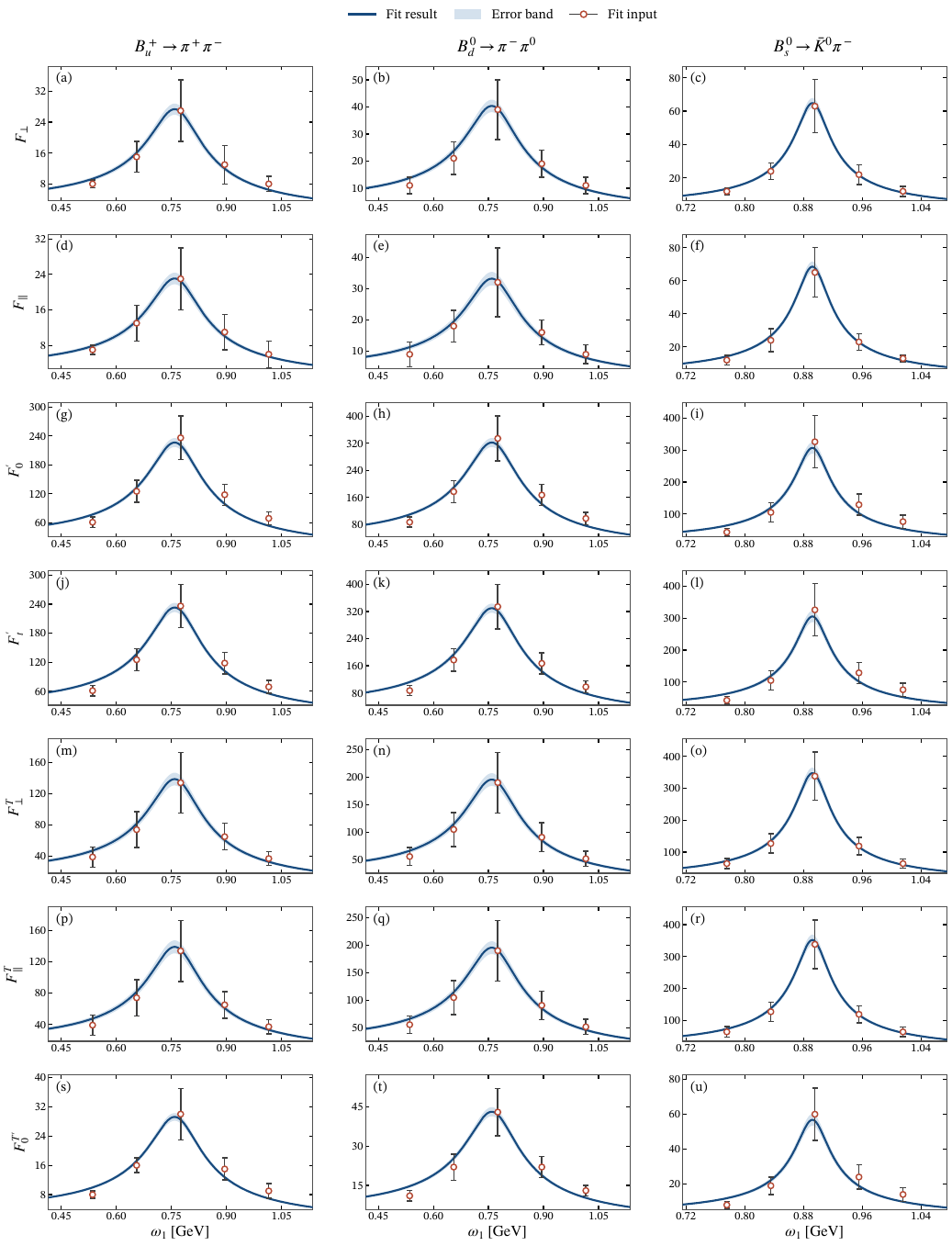}
    \caption{Form-factor curves as functions of $\omega_1$ at $q^2=0$. The points denote the PQCD inputs, the curves and shaded regions are the independent fits and their bands.}
    \label{fig:fitmass}
\end{figure}

\begin{figure}
    \centering
    \includegraphics[width=0.85\linewidth]{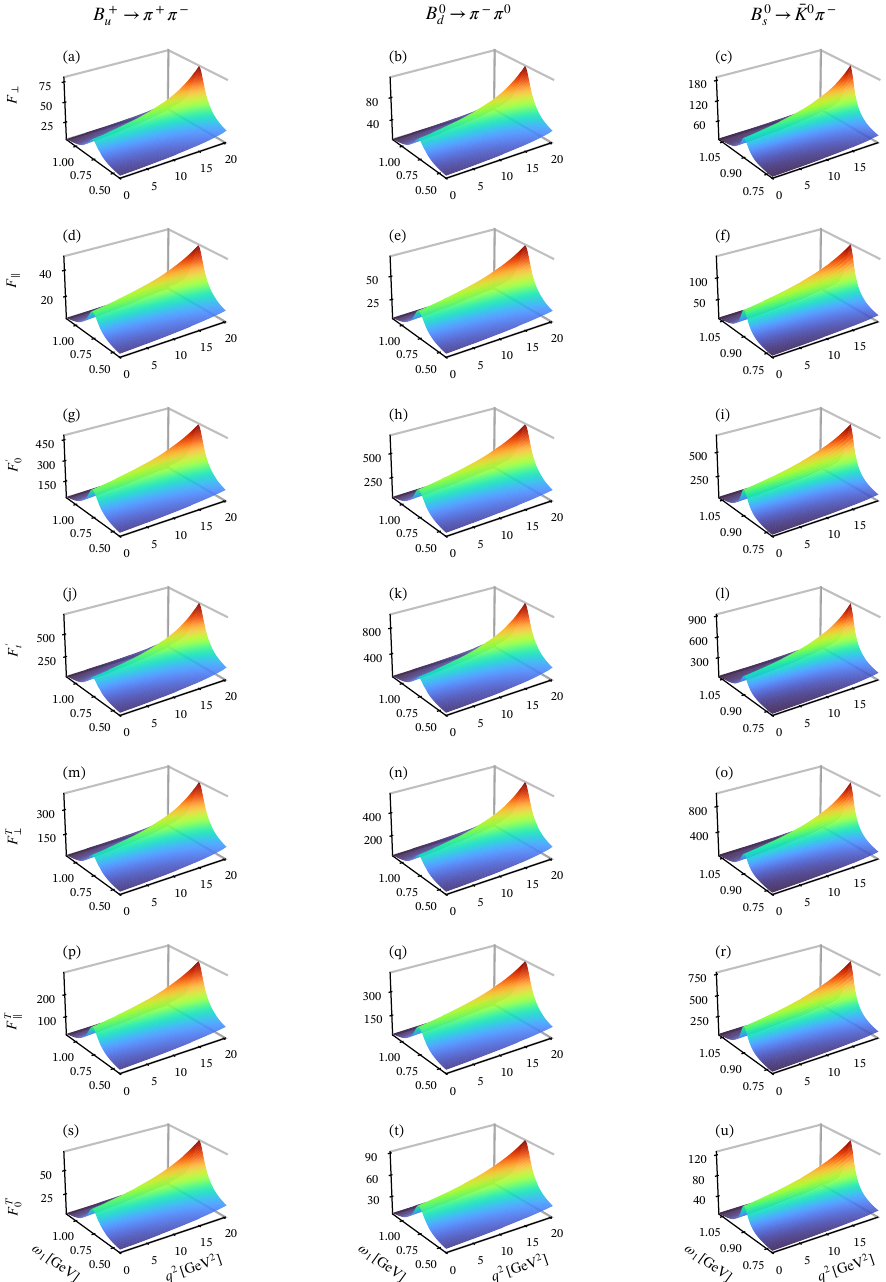}
    \caption{Two-variable form-factor surfaces, the surfaces illustrate the mass and momentum-transfer dependence.}
    \label{fig:fitsurface}
\end{figure}

We perform Bayesian nonlinear least-squares fits following the approach described in Ref.~\cite{Zhang:2026FourBody}, to which we refer the reader for details of the fitting procedure. The fit results are summarized in Table~\ref{tab:fit_para_cov}. Although some form factors share the same value of $F_i(m_R,0)$, this equality holds only at $q^2=0$; their different $q^2$ dependences therefore lead to different fitted parameters $(a_i,c_i)$. Only the vector and axial-vector form factors enter the SM amplitudes considered here. The tensor and pseudotensor form factors provide the hadronic input for investigating possible tensor interactions beyond the SM and their effects on branching fractions. Furthermore, Figs.~\ref{fig:fitq2}, \ref{fig:fitmass},and \ref{fig:fitsurface} provide visualizations of these form factors, illustrating their $q^2$-dependence at the central value of the invariant mass, their $\omega_1$-dependence at $q^2=0$, and three-dimensional surface plots showing their variations with respect to both variables simultaneously.

\begin{table}[htbp]
    \caption{Fit parameters for the independently fitted parameter pairs $(a_i,c_i)$. The pole masses are in GeV, $F_\perp$, $F_\parallel$, and $F_0^{T\prime}$ are dimensionless, whereas $F_0'$, $F_t'$, $F_\perp^T$, and $F_\parallel^T$ are given in units of GeV. The uncertainties in the fitted parameters are obtained by propagating the three sources of uncertainty in the input data points through the fit.}
    \label{tab:fit_para_cov}
    \centering
    \renewcommand{\arraystretch}{1.2}
    \setlength{\tabcolsep}{8pt}
    \begin{tabular}{cccccc}
    \hline\hline
    Decay channel & $F_i$ & $F_i(m_R,0)$ & $m_{i,\mathrm{pole}}$ & $a_i$ & $c_i$ \\
    \hline
    \multirow[c]{7}{*}{$B_u^+\to\pi^+\pi^-$}
    & $F_\perp$ & 27 & 5.325 & $0.87(98)$ & $0.1721(91)$ \\
    & $F_\parallel$ & 23 & 5.724 & $0.90(98)$ & $0.1703(96)$ \\
    & $F^\prime_0$ & 236 & 5.724 & $1.00(96)$ & $0.1627(66)$ \\
    & $F^\prime_t$ & 236 & 5.279 & $0.88(96)$ & $0.1675(68)$ \\
    & $F_\perp^T$ & 134 & 5.325 & $0.97(98)$ & $0.176(10)$ \\
    & $F_\parallel^T$ & 134 & 5.724 & $0.98(98)$ & $0.176(10)$ \\
    & $F_0^{T\prime}$ & 30 & 5.724 & $0.53(95)$ & $0.1654(59)$ \\
    \hline
    \multirow[c]{7}{*}{$B_d^0\to\pi^-\pi^0$}
    & $F_\perp$ & 39 & 5.325 & $0.98(98)$ & $0.176(10)$ \\
    & $F_\parallel$ & 32 & 5.724 & $0.97(99)$ & $0.176(11)$ \\
    & $F^\prime_0$ & 334 & 5.724 & $1.01(96)$ & $0.1636(67)$ \\
    & $F^\prime_t$ & 334 & 5.279 & $0.90(96)$ & $0.1675(68)$ \\
    & $F_\perp^T$ & 190 & 5.325 & $0.95(98)$ & $0.175(10)$ \\
    & $F_\parallel^T$ & 190 & 5.724 & $0.97(98)$ & $0.175(10)$ \\
    & $F_0^{T\prime}$ & 43 & 5.724 & $1.00(96)$ & $0.1703(69)$ \\
    \hline
    \multirow[c]{7}{*}{$B_s^0\to\bar{K}^0\pi^-$}
    & $F_\perp$ & 63 & 5.325 & $0.87(98)$ & $0.0538(25)$ \\
    & $F_\parallel$ & 65 & 5.724 & $0.94(97)$ & $0.0551(25)$ \\
    & $F^\prime_0$ & 326 & 5.724 & $0.89(98)$ & $0.0492(28)$ \\
    & $F^\prime_t$ & 326 & 5.279 & $0.89(99)$ & $0.0489(28)$ \\
    & $F_\perp^T$ & 338 & 5.325 & $0.93(98)$ & $0.0537(27)$ \\
    & $F_\parallel^T$ & 338 & 5.724 & $0.89(98)$ & $0.0544(26)$ \\
    & $F_0^{T\prime}$ & 60 & 5.724 & $0.83(98)$ & $0.0495(29)$ \\
    \hline\hline
    \end{tabular}
\end{table}
\clearpage
\clearpage

%% file: sections/section4.tex
\section{Application to the four-body semileptonic decays }\label{sec:sec4}
\subsection{Four-body branching fractions}
We consider three FCCC channels and six FCNC channels with a dineutrino final state. The numerical branching fractions and their quoted uncertainties are listed in Table~\ref{tab:br_4body}. The results are systematically categorized into discrete $q^2$ bins to facilitate future comparisons with experimental measurements. The mass windows select regions dominated by the $\rho(770)$, $K^*(892)$, and $\phi(1020)$ resonances. The neutral-current predictions use the FCNC form factors of Ref.~\cite{Zhang:2026FourBody} and include three neutrino flavors. The predicted uncertainties, typically on the order of $10\%-20\%$, originate primarily from the parametric uncertainties of the fitting parameters. The relative errors tend to be larger in the highest $q^2$ bins due to the extrapolation behavior of the form factors approaching the kinematic endpoint.

\begin{table}[htbp]
    \caption{Four-body branching fractions in the indicated $q^2$ bins and the corresponding totals. The charged-current results refer to one light charged-lepton species, the dineutrino results include the sum over three neutrino flavors.}
    \label{tab:br_4body}
    \centering
    \renewcommand{\arraystretch}{1.2}
    \begin{tabular}{lcccccc}
    \hline\hline
    Modes& & $[q^2_\text{min},4)$ & $[4,8)$ & $[8,12)$ & $[12,q^2_\text{max}]$ & Total \\
    \hline
    $B_u^+\to\pi^+\pi^-    \ell^+\nu$ &$\mathcal{B}(10^{-4})$    & $0.23\pm0.02$ & $0.28\pm0.03$ & $0.33\pm0.04$ & $0.72\pm0.23$ & $1.56\pm0.24$ \\
    $B_d^0\to\pi^-\pi^0    \ell^+\nu$ &$\mathcal{B}(10^{-4})$    & $0.44\pm0.03$ & $0.53\pm0.05$ & $0.63\pm0.09$ & $1.37\pm0.44$ & $2.97\pm0.45$ \\
    $B_s^0\to\bar{K}^0\pi^-\ell^+\nu$ &$\mathcal{B}(10^{-5})$    & $0.92\pm0.09$ & $1.23\pm0.14$ & $1.57\pm0.19$ & $3.47\pm0.93$ & $7.19\pm0.96$ \\
    $B_u^+\to\pi^+\pi^0    \nu\bar\nu$ &$\mathcal{B}(10^{-7})$   & $0.47\pm0.04$ & $0.57\pm0.06$ & $0.67\pm0.09$ & $1.49\pm0.47$ & $3.21\pm0.49$ \\
    $B_u^+\to K^0\pi^+     \nu\bar\nu$ &$\mathcal{B}(10^{-6})$   & $0.91\pm0.08$ & $1.15\pm0.11$ & $1.39\pm0.18$ & $2.46\pm0.70$ & $5.91\pm0.74$ \\
    $B_d^0\to\pi^+\pi^-    \nu\bar\nu$ &$\mathcal{B}(10^{-7})$   & $0.22\pm0.02$ & $0.26\pm0.03$ & $0.31\pm0.04$ & $0.68\pm0.22$ & $1.46\pm0.22$ \\
    $B_d^0\to K^+\pi^-     \nu\bar\nu$ &$\mathcal{B}(10^{-6})$   & $0.88\pm0.07$ & $1.10\pm0.10$ & $1.33\pm0.16$ & $2.36\pm0.77$ & $5.67\pm0.80$ \\
    $B_s^0\to K^-\pi^+     \nu\bar\nu$ &$\mathcal{B}(10^{-8})$   & $0.93\pm0.09$ & $1.25\pm0.13$ & $1.59\pm0.19$ & $3.53\pm0.94$ & $7.29\pm0.97$ \\
    $B_s^0\to K^+K^-       \nu\bar\nu$ &$\mathcal{B}(10^{-6})$   & $0.35\pm0.03$ & $0.43\pm0.04$ & $0.52\pm0.06$ & $0.86\pm0.25$ & $2.16\pm0.26$ \\
    \hline\hline
    \end{tabular}
\end{table}

To assess the phenomenological consistency of our theoretical framework, Table~\ref{tab:br_4body_compare} compares our predictions for the partial branching fractions of $B_u^+\to\pi^+\pi^-\ell^+\nu_\ell$ with the Belle measurements~\cite{Belle:2020xgu} and the LCSR results~\cite{Cheng:2025hxe}. The dipion invariant mass is restricted to $0.6<\omega_1<0.9~\mathrm{GeV}$, covering the $\rho(770)$ resonance region. Our predictions are consistent with the Belle measurements in all three $q^2$ intervals within the quoted uncertainties. All branching fractions discussed below are given in units of $10^{-5}$.
\begin{itemize}
    \item In the low-$q^2$ region ($q^2\leq4~\mathrm{GeV}^2$), our prediction, $1.91\pm0.15$, is lower than the LCSR result, $2.14\pm0.23\pm0.41$, but remains consistent with it within the quoted uncertainties. Both predictions are also compatible with the Belle measurement, $2.16^{+0.47}_{-0.42}\pm0.23$.
    \item In the intermediate-$q^2$ region ($4<q^2\leq8~\mathrm{GeV}^2$), our prediction, $2.31\pm0.22$, has a central value closer to the Belle measurement, $2.63^{+0.53}_{-0.47}\pm0.32$, than the LCSR prediction, $2.01\pm0.21\pm0.35$. Our result agrees with the experimental measurement within the quoted uncertainties.
    \item In the high-$q^2$ region ($q^2>8~\mathrm{GeV}^2$), our framework yields $8.68\pm2.31$, which is consistent with the Belle measurement, $9.18^{+0.96}_{-0.91}\pm1.02$. No LCSR prediction is quoted for this interval in Table~\ref{tab:br_4body_compare}.
\end{itemize}
The above analysis suggests that our theoretical framework provides a numerically stable description of four-body semileptonic $B$ meson decays across all $q^2$ regions. Its consistency with available data lends support to our predictions, which may serve as useful SM benchmarks for ongoing and future analyses at high-luminosity experiments.

\begin{table}[htbp]
    \caption{Partial branching fractions for $B_u^+\to\pi^+\pi^-\ell^+\nu_\ell$ in units of $10^{-5}$ for $0.6<\omega_1<0.9$ GeV.}
    \label{tab:br_4body_compare}
    \centering
    \renewcommand{\arraystretch}{1.2}
    \begin{tabular}{cccc}
    \hline\hline
    $q^2$ bins [$\mathrm{GeV}^2$] & LCSR~\cite{Cheng:2025hxe} & Belle~\cite{Belle:2020xgu} & This work \\
    \hline
    $q^2\leq 4$   & $2.14\pm0.23\pm0.41$ & $2.16^{+0.47}_{-0.42}\pm0.23$ & $1.91\pm0.15$ \\
    $4<q^2\leq 8$ & $2.01\pm0.21\pm0.35$ & $2.63^{+0.53}_{-0.47}\pm0.32$ & $2.31\pm0.22$ \\
    $8<q^2$       & $\cdots$             & $9.18^{+0.96}_{-0.91}\pm1.02$ & $8.68\pm2.31$ \\
    \hline\hline
    \end{tabular}
\end{table}
\subsection{Branching fractions of three-body decays}
For an isolated narrow resonance, the conventional relation is
\begin{align}\label{eq:nwa}
    {\cal B}(B\to P_1P_2\ell_1\ell_2)\simeq {\cal B}(B\to V\ell_1\ell_2)\times{\cal B}(V\to P_1P_2).
\end{align}
For the secondary vector-meson decays, we adopt the approximate branching fractions
\begin{align}
    \mathcal{B}(\rho^+\to\pi^+\pi^0)&=\mathcal{B}(\rho^0\to\pi^+\pi^-)\simeq1,\notag\\
    \mathcal{B}(K^{*+}\to K^0\pi^+)&=\mathcal{B}(K^{*0}\to K^+\pi^-)\simeq\frac{2}{3},\notag\\
    \mathcal{B}(\phi\to K^+K^-)&\simeq\frac{1}{2}.
\end{align}
Accordingly, the four-body branching fractions are multiplied by $1$, $3/2$, and $2$ for the $\rho$, $K^*$, and $\phi$ channels, respectively. The same prescription applies to the charge-conjugate decay. These secondary branching fractions are treated as fixed inputs, so the uncertainties of the four-body predictions are rescaled by the same factors, without additional contributions from the secondary decays.

\begin{table}
    \caption{Branching fractions for $B\to V\ell^+\nu_\ell$ and $B\to V\nu\bar\nu$ decays, compared with PDG reference values or upper limits and other experimental measurements and theoretical predictions. The results labeled ``This work'' are inferred from the four-body branching fractions using the corresponding strong-decay branching fractions.}
    \label{tab:br_3body}
    \centering
    \renewcommand{\arraystretch}{1.2}
    \begin{tabular}{llc}
    \hline\hline
    Mode & Source & Results \\
    \hline
    $B_u^+\to\rho^0\ell^+\nu_\ell$
    & \textbf{This work} & $(1.56\pm0.24)\times10^{-4}$ \\
    & LCSR~\cite{Wu:2006rd}
    & $(1.46\pm0.15)\times10^{-4}$ \\
    & Belle~\cite{Belle:2013hlo}
    & $(1.83\pm0.10\pm0.10)\times10^{-4}$ \\
    & Belle II~\cite{Belle-II:2024xwh}
    & $(1.625\pm0.079\pm0.180)\times10^{-4}$ \\
    & PDG & $(1.58\pm0.11)\times10^{-4}$ \\
    $B_d^0\to\rho^-\ell^+\nu_\ell$
    & \textbf{This work} & $(2.97\pm0.45)\times10^{-4}$ \\
    & LCSR~\cite{Wu:2006rd}
    & $(2.69\pm0.28)\times10^{-4}$ \\
    & CLEO~\cite{CLEO:2007vpk}
    & $(2.93\pm0.37\pm0.37)\times10^{-4}$ \\    
    & BaBar~\cite{BaBar:2010efp}
    & $(1.75\pm0.15\pm0.27)\times10^{-4}$ \\
    & Belle~\cite{Belle:2013hlo}
    & $(3.22\pm0.27\pm0.24)\times10^{-4}$ \\
    & PDG & $(2.94\pm0.21)\times10^{-4}$ \\
    $B_s^0\to K^{*-}\ell^+\nu_\ell$
    & \textbf{This work} & $(1.08\pm0.14)\times10^{-4}$ \\
    & LCSR~\cite{Wu:2006rd}
    & $(2.91\pm0.26)\times10^{-4}$ \\
    & PDG & $\cdots$ \\
    \hline
    $B_u^+\to\rho^+\nu\bar\nu$
    & \textbf{This work} & $(3.21\pm0.49)\times10^{-7}$ \\
    & PDG & $<3\times10^{-5}$ \\
    $B_u^+\to K^{*+}\nu\bar\nu$
    & \textbf{This work} & $(8.87\pm1.11)\times10^{-6}$ \\
    & SCET+LCSR+LQCD~\cite{Gao:2024vql}
    & $(9.95\pm1.05)\times10^{-6}$ \\
    & PDG & $<4\times10^{-5}$ \\
    $B_d^0\to\rho^0\nu\bar\nu$
    & \textbf{This work} & $(1.46\pm0.22)\times10^{-7}$ \\
    & PDG & $<4\times10^{-5}$ \\
    $B_d^0\to K^{*0}\nu\bar\nu$
    & \textbf{This work} & $(8.51\pm1.20)\times10^{-6}$ \\
    & SCET+LCSR~\cite{Gao:2019lta}
    & $(10.88^{+15.23}_{-6.38})\times10^{-6}$ \\
    & SCET+LCSR+LQCD~\cite{Gao:2024vql}
    & $(8.09\pm0.96)\times10^{-6}$ \\
    & PDG & $<1.8\times10^{-5}$ \\
    $B_s^0\to\bar K^{*0}\nu\bar\nu$
    & \textbf{This work} & $(1.09\pm0.15)\times10^{-7}$ \\
    & PDG & $\cdots$ \\
    $B_s^0\to\phi\nu\bar\nu$
    & \textbf{This work} & $(4.32\pm0.52)\times10^{-6}$ \\
    & PDG & $<5.4\times10^{-3}$ \\
    \hline\hline
    \end{tabular}
\end{table}

Table~\ref{tab:br_3body} summarizes our predictions for the branching fractions of $B\to V\ell^+\nu_\ell$ and $B\to V\nu\bar\nu$ decays, together with the PDG reference values or upper limits~\cite{ParticleDataGroup:2024cfk}, individual experimental measurements, and other theoretical predictions. Our results are inferred from the corresponding four-body branching fractions by dividing by the relevant strong-decay branching fractions of the intermediate vector mesons.
\begin{itemize}
    \item For the charged-current transitions, we obtain $\mathcal{B}(B_u^+\to\rho^0\ell^+\nu_\ell)=(1.56\pm0.24)\times10^{-4}$ and $\mathcal{B}(B_d^0\to\rho^-\ell^+\nu_\ell) =(2.97\pm0.45)\times10^{-4}$. Both results agree well with the corresponding PDG averages and are compatible with the Belle measurements~\cite{Belle:2013hlo}, as well as the Belle II measurement of the charged-$B$ mode~\cite{Belle-II:2024xwh}, within the quoted uncertainties. They are also consistent with the LCSR predictions in Ref.~\cite{Wu:2006rd}. For the neutral-$B$ mode, our result is compatible with the CLEO measurement~\cite{CLEO:2007vpk}, although its central value is higher than that reported by BaBar~\cite{BaBar:2010efp}. For $B_s^0\to K^{*-}\ell^+\nu_\ell$, we predict $\mathcal{B}=(1.08\pm0.14)\times10^{-4}$, substantially below the LCSR estimate of $(2.91\pm0.26)\times10^{-4}$~\cite{Wu:2006rd}. Future measurements of this channel would help distinguish between these predictions.
    \item For the flavor-changing neutral-current transitions, all our predictions lie below the experimental upper limits quoted in the table. Searches for these rare dineutrino modes, including those performed by Belle~\cite{Belle:2013tnz,Belle:2017oht}, provide important constraints on possible new-physics contributions. Our predictions, $\mathcal{B}(B_u^+\to K^{*+}\nu\bar\nu)=(8.87\pm1.11)\times10^{-6}$ and $\mathcal{B}(B_d^0\to K^{*0}\nu\bar\nu)=(8.51\pm1.20)\times10^{-6}$, are consistent with the SCET+LCSR+LQCD results of Ref.~\cite{Gao:2024vql}. The neutral-mode prediction also agrees with the SCET+LCSR result of Ref.~\cite{Gao:2019lta}, which has considerably larger uncertainties. Among the channels with available experimental limits, $B_d^0\to K^{*0}\nu\bar\nu$ has the smallest separation between our predicted rate and its quoted upper limit. By contrast, the bound on $B_s^0\to\phi\nu\bar\nu$ remains more than three orders of magnitude above our prediction of
    $(4.32\pm0.52)\times10^{-6}$.
\end{itemize}
\subsection{Extracted CKM matrix element
\texorpdfstring{$|V_{ub}|$}{Vub}}
Using the form factors obtained above, we extract $|V_{ub}|$
from the partial branching fraction of
$B_u^+\to\pi^+\pi^-\ell^+\nu_\ell$ and the branching fraction
of $B_u^+\to\rho^0\ell^+\nu_\ell$.
The former permits a direct comparison with the measured
four-body rate in the large-recoil region, while the latter
uses the three-body branching fraction obtained through
Eq.~\eqref{eq:nwa} and the available experimental average.
The two extractions thus apply the same hadronic inputs
to different experimental observables and kinematic regions.
In the SM, the branching fraction is proportional to
$|V_{ub}|^2$. Matching the theoretical prediction to the
experimental branching fraction gives
\begin{align}
    |V_{ub}|=|V_{ub}|_{\mathrm{ref}}
    \sqrt{\frac{\Delta\mathcal{B}^{\mathrm{exp}}_{\Omega}}
    {\Delta\mathcal{B}^{\mathrm{th}}_{\Omega}
    (|V_{ub}|_{\mathrm{ref}})}},
    \label{eq:Vub-extraction}
\end{align}
where $\Omega$ denotes the specified integration region
and $|V_{ub}|_{\mathrm{ref}}$ is the reference value used
in the theoretical calculation.
All branching fractions refer to one light charged-lepton
species.

For the four-body decay, we use the Belle measurement
$\Delta\mathcal{B}
=(2.16^{+0.47}_{-0.42}\pm0.23)\times10^{-5}$
in the region
$0.6<m_{\pi\pi}<0.9~\mathrm{GeV}$ and
$0<q^2<4~\mathrm{GeV}^2$~\cite{Belle:2020xgu}.
Combining it with our prediction
$(1.91\pm0.15)\times10^{-5}$
in Table~\ref{tab:br_4body_compare}, we obtain
\begin{align}
    |V_{ub}|_{B\to\pi\pi\ell\nu}=
    \left(3.87\pm0.15{}^{+0.47}_{-0.43}\right)\times10^{-3}.
    \label{eq:Vub-fourbody}
\end{align}
The first and second uncertainties are theoretical and
experimental, respectively.
The theoretical rate is evaluated in the same dipion-mass
and $q^2$ intervals as the measurement, with the finite
width of the $\rho$ resonance included through the
timelike form factor in the two-pion DAs.
The low-$q^2$ interval lies in the large-recoil region,
so this extraction does not require the high-$q^2$
extrapolation of the form factors.

For $B_u^+\to\rho^0\ell^+\nu_\ell$, we use our prediction
$\mathcal{B}=(1.56\pm0.24)\times10^{-4}$
in Table~\ref{tab:br_3body}.
As discussed in the preceding subsection, this branching
fraction is obtained from the four-body rate integrated
over $0.3<m_{\pi\pi}<1.1~\mathrm{GeV}$ and the full physical
$q^2$ range through Eq.~\eqref{eq:nwa}, with
$\mathcal{B}(\rho^0\to\pi^+\pi^-)\simeq1$.
Combining it with the PDG average
$(1.58\pm0.11)\times10^{-4}$~\cite{ParticleDataGroup:2024cfk},
we find
\begin{align}\label{eq:Vub-rho}
    |V_{ub}|_{B\to\rho\ell\nu}=\left(3.66\pm0.28\pm0.13\right)\times10^{-3},
\end{align}
where the uncertainties have the same ordering as in
Eq.~\eqref{eq:Vub-fourbody}. 

The quoted PDG average does not specify a common dipion-mass
window for the measurements entering the average.
We therefore test the sensitivity of our extraction to
the integration interval by extending the nominal window
$0.30<m_{\pi\pi}<1.10~\mathrm{GeV}$ to
$0.28<m_{\pi\pi}<1.50~\mathrm{GeV}$.
Using the same hadronic inputs and integrating over the
full physical $q^2$ range in each mass interval, we obtain
\begin{align}
    \Delta\mathcal{B}(B_u^+\to\pi^+\pi^-\ell^+\nu_\ell)
    =
    \begin{cases}
    (5.85\pm1.87)\times10^{-8},
    & 0.28<m_{\pi\pi}<0.30~\mathrm{GeV},\\
    (1.56\pm0.24)\times10^{-4},
    & 0.30<m_{\pi\pi}<1.10~\mathrm{GeV},\\
    (3.37\pm0.37)\times10^{-6},
    & 1.10<m_{\pi\pi}<1.30~\mathrm{GeV},\\
    (1.30\pm0.12)\times10^{-6},
    & 1.30<m_{\pi\pi}<1.50~\mathrm{GeV}.
    \end{cases}
\end{align}
The central values in the three additional intervals
amount to $0.04\%$, $2.2\%$, and $0.8\%$ of the rate
in the nominal window, respectively. Thus, extending the
integration interval to $0.28<m_{\pi\pi}<1.50~\mathrm{GeV}$
increases the calculated rate by about $3.0\%$.
With the experimental input fixed, the corresponding
central value of $|V_{ub}|$ decreases from
$3.66\times10^{-3}$ to $3.61\times10^{-3}$, a shift of
about $1.5\%$, smaller than the quoted theoretical
uncertainty. Since the $\rho(770)$ contribution is
expected to be suppressed at dipion masses well above
its resonance region, and the contributions in the two
highest-mass intervals are already small and decreasing,
we restrict this test to $m_{\pi\pi}<1.50~\mathrm{GeV}$.
The results indicate that the extracted branching fraction
and $|V_{ub}|$ are weakly sensitive to the tested extension
of the mass window within the adopted $\rho(770)$ model.

As a complementary cross-check, we calculate the
four-body partial rate in the dipion-mass interval
$0.554<m_{\pi\pi}<0.996~\mathrm{GeV}$ used in the
Belle II analysis. Combining this rate with the Belle II
branching fraction
$(1.625\pm0.079\pm0.180)\times10^{-4}$~\cite{Belle-II:2024xwh},
measured in the same interval, we obtain
\begin{align}
    |V_{ub}|_{B\to\rho\ell\nu}=(3.88\pm0.34\pm0.23)\times10^{-3},
\end{align}
where the uncertainties are theoretical and experimental,
respectively.
This extraction is consistent with the one based on the PDG average.

For comparison with other determinations, we discuss the
following results.
\begin{itemize}
    \item
    Using the same Belle four-body bin, the two-pion LCSR
    analysis~\cite{Cheng:2025hxe} obtains
    $|V_{ub}|=(3.84\pm0.50\pm0.45)\times10^{-3}$,
    with theoretical and experimental uncertainties,
    respectively.
    Its central value differs from ours by less than $1\%$.
    Both calculations employ two-pion DAs, but use
    different methods to evaluate the transition form
    factors. Our calculation uses $k_T$ factorization
    and retains the dominant $P$ wave, whereas the LCSR
    analysis also includes contributions beyond the
    $P$ wave.
    With a common experimental input, the close central
    values indicate similar integrated-rate normalizations
    in this bin. They do not imply agreement of all
    individual form factors.
    \item
    For $B\to\rho\ell\nu_\ell$, the LCSR
    analysis~\cite{Bharucha:2015bzk} obtains
    $|V_{ub}|=(3.36\pm0.17\pm0.34)\times10^{-3}$
    from Belle data at $q^2<8~\mathrm{GeV}^2$,
    where the uncertainties are experimental and theoretical.
    Using correlated constraints from the same form-factor
    calculation, the Belle II analysis~\cite{Belle-II:2024xwh}
    finds
    $|V_{ub}|=(3.19\pm0.12\pm0.18\pm0.26)\times10^{-3}$,
    with statistical, systematic, and theoretical
    uncertainties, respectively.
    These extractions use $B\to\rho$ form factors,
    while our three-body branching fraction is obtained
    from the $B\to\pi\pi$ calculation through
    Eq.~\eqref{eq:nwa}.
    Our central value is higher, but remains compatible
    with both determinations within the quoted uncertainties.
    The analyses differ in their hadronic inputs,
    experimental datasets, and extraction procedures;
    the difference between the central values therefore
    cannot be attributed to finite-width effects alone.
    \item
    The finite-width analysis~\cite{Meissner:2013pba}
    gives $|V_{ub}|=(3.58\pm0.31)\times10^{-3}$
    for $0<q^2<16~\mathrm{GeV}^2$ by rescaling the original
    BaBar extraction to account for the resonance fraction
    within its dipion-mass window.
    The quoted uncertainty does not include the
    form-factor uncertainty.
    Using BaBar and Belle data over the same $q^2$ range,
    the SCET-based LCSR calculation~\cite{Gao:2019lta}
    obtains
    $|V_{ub}|=(3.05^{+1.34+0.19}_{-1.30-0.20})
    \times10^{-3}$,
    with theoretical and experimental uncertainties,
    respectively.
    This calculation employs $B$ meson DAs and includes
    radiative corrections at leading power and
    higher-twist contributions at tree level.
    Its sizable theoretical uncertainty reflects the
    sensitivity to the inverse moment and shapes of the
    $B$ meson DAs.
    Our results are compatible with these determinations
    within the quoted uncertainties.
\end{itemize}

The above analysis applies the two-meson form factors
to the extraction of $|V_{ub}|$ from both the four-body
partial rate and the three-body branching fraction
obtained through the narrow-width relation.
The explicit dependence on $m_{\pi\pi}$ and $q^2$
allows direct comparisons with measurements in specified
kinematic intervals.
More precise partial branching fractions in the
large-recoil region would further constrain $|V_{ub}|$
and test the two-meson DAs employed in this work.

%% file: sections/section5.tex
\section{Conclusions}\label{sec:sec5}
We have studied the four-body semileptonic decays
$B\to P_1P_2\ell\nu_\ell$ and
$B\to P_1P_2\nu\bar\nu$ in the regions dominated by
the $P$-wave resonances $\rho(770)$, $K^*(892)$,
and $\phi(1020)$.
The charged-current $B\to\pi\pi$ and $B_s\to K\pi$
form factors have been calculated in the PQCD approach
using two-meson DAs, while the corresponding FCNC
form factors are taken from our companion study of
the charged-dilepton modes.

Combining the resonance line shapes with a pole-modified
$z$ expansion, we have constructed a parametrization
of the form factors in both the meson-pair invariant mass
and $q^2$. This parametrization retains the finite widths
of the intermediate resonances and extends the
large-recoil results over the physical $q^2$ range.
We have predicted branching fractions for three
charged-current and six neutral-current channels
in specified mass and $q^2$ intervals, with the
dineutrino rates summed over three neutrino flavors.
The predicted partial branching fractions for
$B_u^+\to\pi^+\pi^-\ell^+\nu_\ell$ are compatible with
the Belle measurements within the quoted uncertainties.
Using the narrow-width relation, we have also extracted
the corresponding $B\to V\ell\nu_\ell$ and
$B\to V\nu\bar\nu$ branching fractions.

From the Belle partial branching fraction for
$B_u^+\to\pi^+\pi^-\ell^+\nu_\ell$ in
$0.6<m_{\pi\pi}<0.9~\mathrm{GeV}$ and
$0<q^2<4~\mathrm{GeV}^2$, we obtain
$|V_{ub}|=(3.87\pm0.15{}^{+0.47}_{-0.43})\times10^{-3}$.
Using the $B_u^+\to\rho^0\ell^+\nu_\ell$ branching fraction
obtained through the narrow-width relation and the
corresponding PDG average, we find
$|V_{ub}|=(3.66\pm0.28\pm0.13)\times10^{-3}$.
The first and second uncertainties are theoretical and
experimental, respectively.
The two determinations are compatible within the
quoted uncertainties and are consistent with the
exclusive determinations discussed above.

The dependence of the form factors on the meson-pair
invariant mass and $q^2$ allows direct comparisons with
measurements in specified kinematic regions.
More precise measurements of partial branching fractions
at large recoil would test our predictions and improve
the determination of $|V_{ub}|$.